\documentclass[aps,prb,reprint,superscriptaddress,longbibliography,floatfix]{revtex4-2}

\usepackage{amsmath}
\usepackage{amssymb}
\usepackage{bm}
\usepackage{graphicx}
\usepackage{booktabs}
\usepackage[colorlinks=true,allcolors=blue]{hyperref}
\hypersetup{
 pdftitle={Spin Fluctuations in La3Ni2O7 at High and Low Pressures},
 pdfauthor={Shuhong Tang and Liang-Jian Zou}
}
\newcommand{\LNO}{\mathrm{La}_{3}\mathrm{Ni}_{2}\mathrm{O}_{7}}
\newcommand{\kk}{\bm{k}}
\newcommand{\qq}{\bm{q}}
\newcommand{\QQ}{\bm{Q}}

\newcommand{\Tr}{\operatorname{Tr}}
\newcommand{\ii}{\mathrm{i}}

\begin{document}

\title{\texorpdfstring{Spin Fluctuations in $\LNO$ at High and Low Pressures}{Spin Fluctuations in La3Ni2O7 at High and Low Pressures}}

\author{Shuhong Tang}
\affiliation{Key Laboratory of Materials Physics, Institute of Solid State Physics, Hefei Institutes of Physical Science (HFIPS), Chinese Academy of Sciences, Hefei 230031, China}
\affiliation{Science Island Branch of Graduate School, University of Science and Technology of China, Hefei 230026, China}

\author{Liang-Jian Zou}
\email{zou@theory.issp.ac.cn}
\affiliation{Key Laboratory of Materials Physics, Institute of Solid State Physics, Hefei Institutes of Physical Science (HFIPS), Chinese Academy of Sciences, Hefei 230031, China}
\affiliation{Science Island Branch of Graduate School, University of Science and Technology of China, Hefei 230026, China}

\date{July 29, 2026}

\begin{abstract}
To understand the relation between the low-pressure (LP) spin-density wave (SDW) and high-pressure (HP) superconductivity in bilayer $\LNO$, we examine how crystal symmetry reorganizes correlated spin fluctuations.  Based on eight-orbital models for the LP and HP phases, we combine the dynamical mean-field theory (DMFT) and the dual Bethe--Salpeter equation (DBSE), compare their electronic spectra and momentum-dependent spin susceptibilities, and analyze the spin-fluctuation-mediated superconducting pairing.  We find that the LP response selects $\QQ_{\mathrm{LP}}/\pi=(0,1)$ in Amam coordinates, consistent with the measured stripe periodicity.  Its leading eigenmode is a predominantly $d_{z^{2}}$ local spin-density fluctuation with interlayer antiferromagnetic (AFM) alignment.  In HP this channel remains strong but peaks at two $C_4$-related wave vectors.  Spin fluctuations near one wave vector increase the inverse collective susceptibility at the other.  This competition can suppress static single-$Q$ order without quenching the interlayer AFM fluctuations, which provide the dominant positive contribution to sign-changing $A_{1g}$ pairing. Reducing the magnitude of the vertical $d_{z^2}$ hopping while preserving $C_4$ symmetry further strengthens pairing: the AFM contribution grows more than the opposing interlayer ferromagnetic contribution.
\end{abstract}

\maketitle

\section{Introduction}
\label{sec:introduction}

The discovery of superconducting signatures near $80$~K in pressurized $\LNO$ has established the bilayer Ruddlesden--Popper nickelates as a distinct platform for unconventional high-temperature superconductivity~\cite{Sun2023Nature}.  Subsequent measurements obtained a zero-resistance state and a strange-metal normal-state resistivity in oxygen-controlled single crystals~\cite{Zhang2024NatPhys}.  The strong variation among samples and pressure conditions, together with the influence of inner-apical oxygen vacancies, indicates that superconductivity is intertwined with both structural and stoichiometric reconstruction~\cite{Wang2024JACS,Dong2024Nature}.

The relation between crystal symmetry and superconductivity is nevertheless not one-to-one.  At ambient pressure, the conventional bilayer phase is orthorhombic Amam, with tilted NiO$_6$ octahedra and a bent interlayer Ni--O--Ni bond.  Pressure straightens this bond and reduces the orthorhombic distortion: diffraction studies identify an Amam-to-Fmmm reconstruction near the onset of superconductivity and, under some low-temperature conditions, a tetragonal $I4/mmm$ phase within the superconducting pressure range~\cite{Sun2023Nature,Wang2024JACS}.  Other hydrostatic measurements find bulk superconductivity well before complete tetragonalization, while oxygen-annealed tetragonal crystals can remain nonsuperconducting under pressure even when orthorhombic crystals from the same study superconduct~\cite{Li2025NSR,Shi2025NatCommun}.  Conversely, compressive epitaxy stabilizes fourfold-symmetric films and strongly tunes their superconducting transition~\cite{Ko2025NatureFilm,Osada2025CommunPhys,Bhatt2026NatureStrain}.  These observations show that tetragonal symmetry is neither a universal prerequisite nor a sufficient condition for superconductivity, but they also establish lattice symmetry as an important control of the electronic and magnetic states.

To understand how lattice symmetry affects magnetism, we start from the pronounced density-wave instability of $\LNO$ at low pressure.  Thermodynamic and transport anomalies near $150$~K were originally associated with density-wave formation~\cite{Liu2023SciChina}.  Nuclear magnetic resonance subsequently identified the transition as predominantly magnetic and found evidence consistent with a double-spin-stripe state~\cite{Zhao2025SciBull}.  Resonant inelastic x-ray scattering observed dispersive magnetic excitations that soften near the in-plane wave vector $(1/4,1/4)$ in tetragonal reciprocal-lattice units~\cite{Chen2024NatCommun}.  Resonant soft-x-ray scattering and polarization analysis further resolved unidirectional diagonal bicollinear spin stripes, without the large charge disproportionation characteristic of many single-layer nickelates~\cite{Gupta2025NatCommun}.  In single crystals, neutron spectroscopy resolves stripe excitations whose intensity varies with out-of-plane momentum as expected for antiferromagnetic coupling within each bilayer~\cite{Chen2026NatMater}.  These results place the low-pressure spin-density wave (SDW) in direct proximity, in the pressure-temperature phase diagram, to the high-pressure superconducting state.

The central problem is to establish which magnetic fluctuations connect the low-pressure (LP) SDW to high-pressure (HP) superconductivity, and how restoration of in-plane symmetry changes their ordering tendency and pairing role.  Competition between magnetic wave vectors has been proposed as a link between magnetic frustration and pairing~\cite{Xu2025PRB}; a recent functional-renormalization-group study explicitly identified reduced orthorhombicity and symmetry-related SDW fluctuations as a route toward superconductivity in bilayer nickelates~\cite{Botzel2026Symmetry}.  The pronounced orbital-dependent electronic renormalization~\cite{Yang2024ARPES,Liu2024Optics,Lechermann2023PRB} motivates examining this connection with a dynamical mean-field theory (DMFT)-based magnetic response.  In particular, it remains important to resolve which correlated interlayer components promote or oppose a given gap.  This goes beyond the correlation-induced change of pairing symmetry studied in our earlier work~\cite{Tang2026Pairing}.

In this work, we use eight-orbital tight-binding (TB) models, DMFT, and the dual Bethe--Salpeter equation (DBSE) to trace the magnetic channel associated with the LP double stripe into the HP phase of $\LNO$.  The LP response reproduces the measured stripe period and identifies a predominantly $d_{z^2}$, interlayer-antiferromagnetic (AFM) mode.  A similar mode remains strong in HP but peaks at two symmetry-related wave vectors.  Using these modes and the HP electronic propagator, we find that fluctuations at one wave vector oppose static single-$Q$ order at the other.  The pairing kernel shows why the survival of this channel matters: interlayer-AFM fluctuations favor a sign-changing $A_{1g}$ gap, whereas interlayer-ferromagnetic (FM) fluctuations partly offset their contribution. 
The rest of this paper is organized as follows:
Section~\ref{sec:methods} describes the models and computational methods.  Section~\ref{sec:results} compares the electronic spectra and magnetic responses of the two phases, relates the LP double stripe to competing HP fluctuations, and examines how interlayer hopping affects pairing.  Section~\ref{sec:conclusion} summarizes the implications for superconductivity under pressure.

\section{Model and Methods}
\label{sec:methods}

\subsection{Eight-orbital model}
\label{subsec:tb}

We retain the two Ni-$e_g$ orbitals $x\equiv d_{x^{2}-y^{2}}$ and $z\equiv d_{3z^{2}-r^{2}}$ on four Ni sites, giving eight orbitals in the Amam cell.  For each spin, the common basis is
$(tA_x,tA_z,tB_x,tB_z,bA_x,bA_z,bB_x,bB_z)$, where $t$ and $b$ denote the top and bottom NiO$_2$ layers and $A,B$ are the two in-plane Ni sublattices at fractional coordinates $(0,0)$ and $(1/2,1/2)$, respectively.  The LP hopping parameters are taken directly from the eight-orbital bilayer tight-binding model constructed by Liu \textit{et al.} for ambient-pressure Amam $\LNO$~\cite{Liu2025PRB}.  The HP hopping parameters are taken from the four-orbital Ni-$e_g$ Wannier Hamiltonian constructed by Xia \textit{et al.} for the tetragonal $I4/mmm$ structure at 30~GPa~\cite{Xia2025NatCommun}.  To compare the two phases in the LP cell and Brillouin zone, we fold the primitive two-Ni HP Hamiltonian exactly into the corresponding four-Ni, eight-orbital Amam representation.  This folding does not refit or truncate the HP hopping parameters and preserves the source band dispersion.  The one-particle matrix $h_0(\kk)$ is the Fourier transform of these Wannier hoppings, with each matrix element retaining the full displacement between the two Wannier centers, including their intracell offset.

We define the physical tetragonal axes $\mathbf a_{x,t}$ and $\mathbf a_{y,t}$ along the in-plane Ni--O bonds; the subscripts $A$ and $t$ denote Amam and tetragonal coordinates.  The common Amam vectors are $\mathbf a_{1,A}=\mathbf a_{x,t}+\mathbf a_{y,t}$ and $\mathbf a_{2,A}=\mathbf a_{x,t}-\mathbf a_{y,t}$, with $\mathbf b_{1,A}=(\mathbf b_{x,t}+\mathbf b_{y,t})/2$ and $\mathbf b_{2,A}=(\mathbf b_{x,t}-\mathbf b_{y,t})/2$.  A momentum $\qq_A=(q_{1,A},q_{2,A})$ therefore corresponds to $\qq_t=(q_{x,t},q_{y,t})$ through $q_{1,A}=q_{x,t}+q_{y,t}$ and $q_{2,A}=q_{x,t}-q_{y,t}$, or inversely $q_{x,t}=(q_{1,A}+q_{2,A})/2$ and $q_{y,t}=(q_{1,A}-q_{2,A})/2$.  This relation is used both to compare the LP response with experiments quoted in pseudo-tetragonal reciprocal-lattice units and to unfold the folded HP momenta into the physical tetragonal Brillouin zone.

We denote the eight-component fermion operator at crystal momentum $\kk$ and spin $\sigma$ by $\Psi_{\kk\sigma}$.  The interacting Hamiltonian is
\begin{equation}
 H=\sum_{\kk\sigma}\Psi_{\kk\sigma}^{\dagger}
 [h_0(\kk)-\mu]\Psi_{\kk\sigma}
 +\sum_i H_{\mathrm K}^{(i)},
 \label{eq:hamiltonian}
\end{equation}
where $\mu$ is the chemical potential and $H_{\mathrm K}^{(i)}$ is the rotationally invariant Kanamori interaction on Ni site $i$, with intraorbital repulsion $U$, interorbital repulsion $U'=U-2J$, and Hund coupling $J$~\cite{Kanamori1963PTP}.  The chemical potential is adjusted to maintain the spin-summed filling $N=6$ electrons per four-Ni cell.

\subsection{DMFT and dual Bethe--Salpeter equation}
\label{subsec:dmft}

Local dynamical correlations are treated with single-site DMFT~\cite{Georges1996RMP}.  We solve the multiorbital impurity problems using the hybridization-expansion continuous-time quantum Monte Carlo method~\cite{Werner2006PRL,Gull2011RMP}.  We use the Toolbox for Research on Interacting Quantum Systems (\textsc{triqs}) and \textsc{w2dynamics} to calculate one- and two-particle quantities~\cite{Parcollet2015CPC,Seth2016CPC,Wallerberger2019CPC}.  We set $k_B=1$, write the inverse temperature as $\beta=T^{-1}$, and denote fermionic Matsubara frequencies by $\nu_n=(2n+1)\pi/\beta$.  The lattice Green function is
\begin{equation}
 G(\kk,\ii\nu_n)=
 \left[(\ii\nu_n+\mu)I-h_0(\kk)-\Sigma(\ii\nu_n)\right]^{-1},
 \label{eq:lattice_green}
\end{equation}
where $\Sigma$ is the local, orbital-dependent self-energy.  Real-frequency spectra are obtained by maximum-entropy continuation~\cite{Jarrell1996PhysRep} and evaluated as $A(\kk,\omega)=-\pi^{-1}\operatorname{Im}\Tr G(\kk,\omega)$, with the trace over the eight orbitals.

The static momentum-dependent longitudinal susceptibility is obtained from the converged DMFT one- and two-particle quantities using the dual Bethe--Salpeter equation~\cite{vanLoon2024DBSE}, which incorporates the local impurity vertex into the lattice response.  We use the spin bilinears $O^z_{ab}=(c^\dagger_{a\uparrow}c_{b\uparrow}-c^\dagger_{a\downarrow}c_{b\downarrow})/\sqrt{2}$; on the orbital diagonal this is $\sqrt{2}S^z_a$.  After summing over the internal fermionic frequencies, we obtain the static susceptibility matrix $\chi(\qq)$ in the basis of 64 spin bilinears.  We use the particle--hole index convention $M_{(a,b),(d,c)}=\chi_{abcd}$.  The small anti-Hermitian sampling component is checked before explicitly taking the Hermitian part.  Its eigenmodes satisfy
\begin{equation}
 \chi(\qq)v_n(\qq)=\lambda_n(\qq)v_n(\qq),
 \qquad \lambda_1\geq\lambda_2\geq\cdots,
 \label{eq:susceptibility_eigenproblem}
\end{equation}
and the plotted quantity is $\lambda_{\max}(\qq)=\lambda_1(\qq)$, in eV$^{-1}$.  The electron and transfer meshes contain $N_k\times N_k$ and $N_q\times N_q$ momenta, respectively, with $N_k=N_q=48$, out-of-plane transfer $q_z=0$, and fermionic-frequency cutoff $N_\nu=10$ in the dual construction.  Both LP and HP use $\beta=50$~eV$^{-1}$, $U=5.0$~eV, and $J=0.6$~eV.  The electronic spectra in Fig.~\ref{fig:spectra} use the same temperature and interactions.

\subsection{Pairing analysis}
\label{subsec:analysis}

We construct a static effective singlet interaction from the DBSE magnetic susceptibility following the multiorbital spin-fluctuation formalism~\cite{Graser2009NJP,Scalapino2012RMP}.  The matrices $U_s$ and $U_c$ are the spin- and charge-channel Kanamori tensors.  Their same-site index patterns $aaaa$, $abab$, $aabb$, and $abba$ ($a\ne b$ in the latter three) carry spin-channel elements $U$, $U'$, $J$, and $J$, and charge-channel elements $U$, $-U'+2J$, $2U'-J$, and $J$, respectively.  We use $U'=U-2J$ and pair hopping $J'=J$; elements connecting different Ni sites vanish.  In particle--hole ($\mathrm{ph}$) notation, the effective vertex is
\begin{equation}
 \Gamma_{\mathrm{ph}}(\qq)=
 \frac{3}{2}U_s\chi(\qq)U_s+\frac{1}{2}(U_s+U_c).
 \label{eq:pairing_vertex}
\end{equation}
The factor $3/2$ follows from spin SU(2) symmetry for the longitudinal spin operator defined above.  We retain the spin-fluctuation and instantaneous Kanamori terms and omit the charge-polarization term.  The scale $U_{\mathrm{pair}}$ changes the tensors in Eq.~(\ref{eq:pairing_vertex}) at fixed $J_{\mathrm{pair}}/U_{\mathrm{pair}}=0.12$, while the previously calculated DBSE response is held fixed; it is distinct from the DMFT interaction $U$.

The static DMFT Fermi surface (FS) is the zero-energy contour of the effective one-particle Hamiltonian $h_0(\kk)+\operatorname{Re}\Sigma(0)-\mu I$.  We extract its contours on an $N_{\mathrm{FS}}\times N_{\mathrm{FS}}$ mesh with $N_{\mathrm{FS}}=400$.  After transforming the particle--hole tensor to Cooper-pair order, imposing singlet symmetry, and projecting it onto these contours, we obtain the linearized gap equation for the superconducting (SC) pairing eigenvalue:
\begin{equation}
 -\sum_j\sqrt{\mathcal W_i}\,\Gamma_{ij}^{\mathrm{FS}}\sqrt{\mathcal W_j}\,\phi_j
 =\lambda_{\mathrm{SC}}\phi_i,
 \label{eq:gap_equation}
\end{equation}
where $i,j$ label Fermi-surface contour segments and $\Gamma_{ij}^{\mathrm{FS}}$ is the projected singlet interaction.  The weighted gap eigenvector is $\phi_i=\sqrt{\mathcal W_i}\Delta_i$, whereas $\Delta_i$ is the physical gap plotted on the contours.  We use $\mathcal W_i=d\ell_i/|\nabla_{\!\boldsymbol\kappa}\epsilon_i|$, with fractional momenta $\boldsymbol\kappa=\kk/(2\pi)$ and segment lengths measured in the same coordinates.  The velocity derives from the static effective dispersion, without a separate quasiparticle-residue factor.  The dimensionless $\lambda_{\mathrm{SC}}$ is a static pairing diagnostic, not a calculation of the superconducting transition temperature.  Even-parity solutions are classified into the $A_{1g}$, $B_{1g}$, $B_{2g}$, and $A_{2g}$ representations of $D_{4h}$ using its in-plane $D_4$ operations.  Relative to the physical Ni--O axes, $B_{1g}$ and $B_{2g}$ transform as $\cos k_{x,t}-\cos k_{y,t}$ and $\sin k_{x,t}\sin k_{y,t}$, respectively.

\section{Numerical Results}
\label{sec:results}

\subsection{Correlated electronic structure}
\label{subsec:electronic_reconstruction}

\begin{figure*}[t]
 \includegraphics[width=\textwidth]{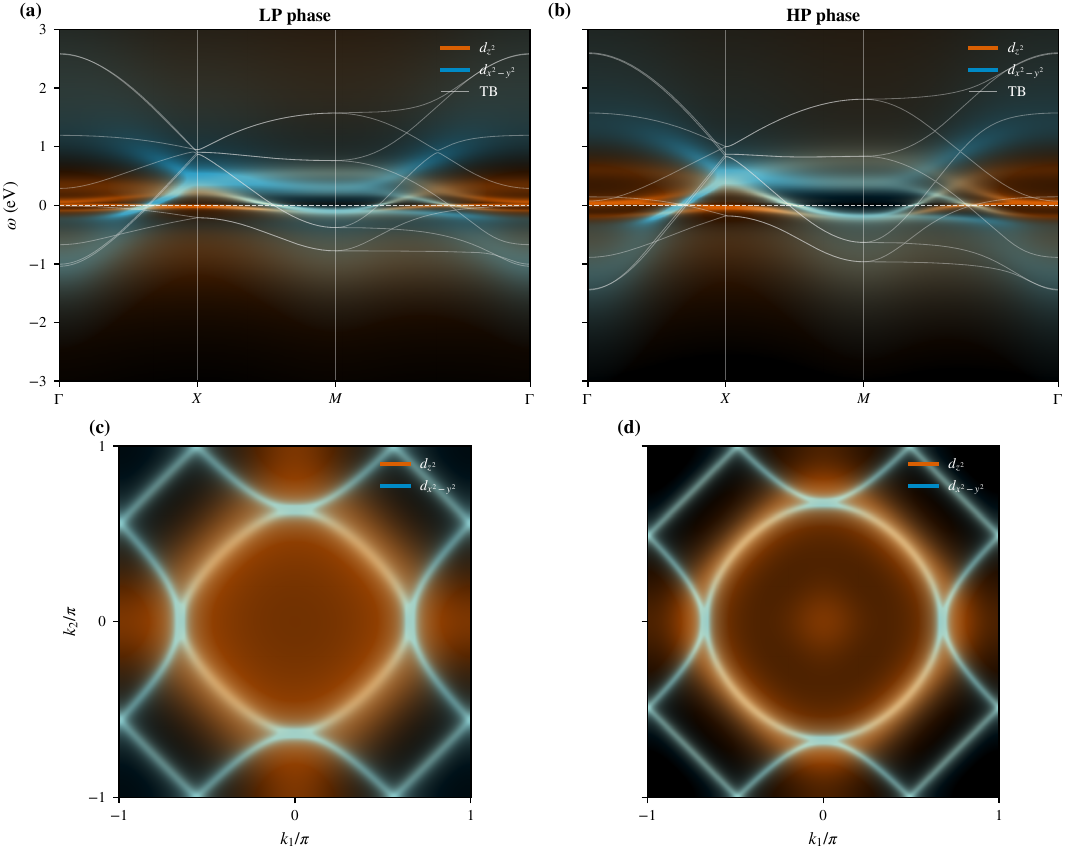}
 \caption{Orbital-resolved electronic reconstruction.  (a,b) DMFT spectral functions $A(\kk,\omega)$ with bare-TB bands superposed as thin light-gray reference curves.  (c,d) Zero-energy DMFT spectral weight $A(\kk,0)$ without superposed TB contours.  These electronic spectra use $\beta=50$~eV$^{-1}$, $U=5$~eV, $J=0.6$~eV, and filling $N=6$ in both phases.  Orange and cyan denote $d_{z^2}$ and $d_{x^2-y^2}$ spectral weight, respectively.  Each panel has its own intensity scale.}
 \label{fig:spectra}
\end{figure*}

Figure~\ref{fig:spectra} compares the orbital-resolved DMFT spectra and zero-energy spectral weight of the two eight-orbital Hamiltonians at a common temperature.  The superposed bare-TB bands provide an unrenormalized dispersion reference at filling $N=6$.  Correlations shift and narrow the low-energy features without changing their band connectivity, while differences in the LP and HP bilayer structures change the $d_{z^2}$ bonding--antibonding splitting and the relative position of the dispersive $d_{x^2-y^2}$ bands.  The central and outer spectral sheets consequently differ between LP and HP.  To identify the spin correlations supported by these electronic states, we turn to the momentum dependence and orbital character of the spin susceptibility.

\subsection{Low-pressure double-stripe magnetism}
\label{subsec:q_selection}

\begin{figure*}[t]
 \includegraphics[width=\textwidth]{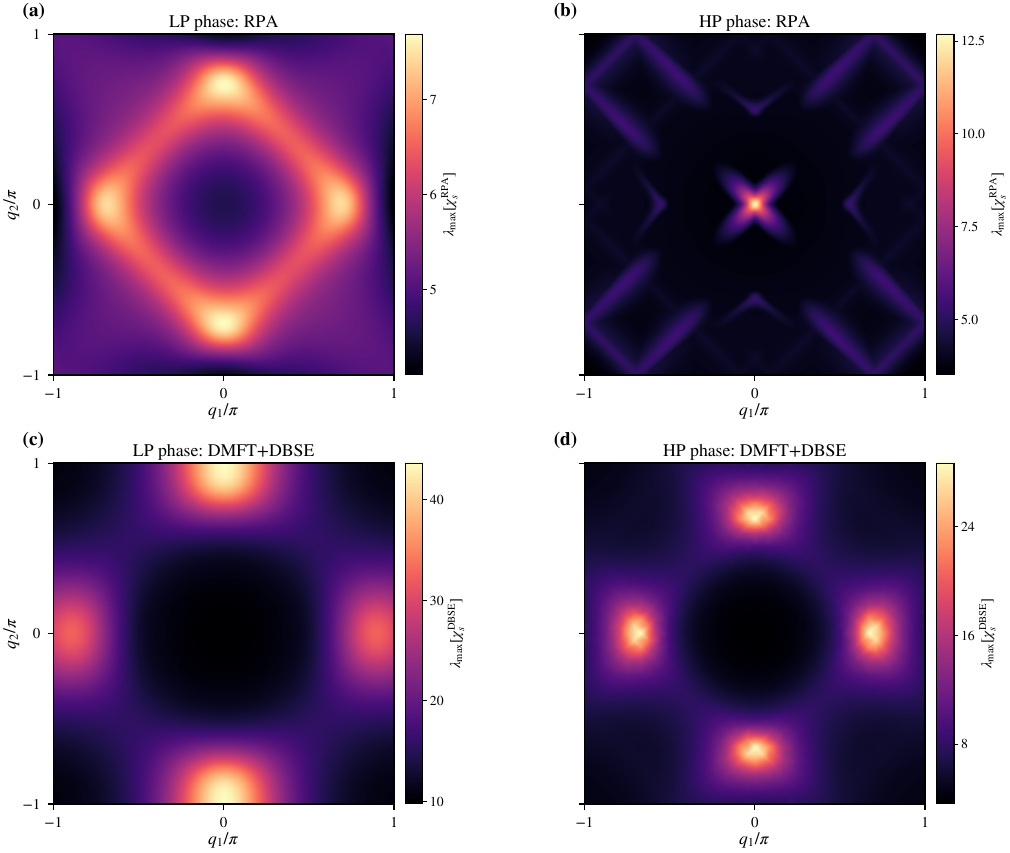}
 \caption{RPA and DMFT+DBSE momentum selection.  Largest eigenvalue of the static magnetic response in the $\Gamma$-centered Amam first Brillouin zone.  (a,b) Bare-TB RPA references for LP and HP at $\beta=50$~eV$^{-1}$.  Their maximum Stoner factors $\max_{\qq}\lambda_{\max}[U_s\chi^0(\qq)]$ are fixed at 0.9, with $\chi^0$ the bare particle--hole bubble.  (c,d) LP and HP DBSE responses at $\beta=50$~eV$^{-1}$, $U=5$~eV, and $J=0.6$~eV, using $48\times48$ electron and transfer meshes.  The LP DBSE peak is at $(0,1)\pi$, whereas the RPA reference peaks near $(0,0.70)\pi$; the HP star has representatives $\QQ_x/\pi=(2/3,0)$ and $\QQ_y/\pi=(0,2/3)$.  Color scales are independent.}
 \label{fig:susceptibility}
\end{figure*}

The largest eigenvalue $\lambda_{\max}(\qq)$ selects the most susceptible orbital-bilinear combination without imposing an orbital trace.  It peaks at $\QQ_{\mathrm{LP}}/\pi=(0,1)$ in Amam coordinates [Fig.~\ref{fig:susceptibility}(c)].  The coordinate relation above gives $(1/4,-1/4)$ in pseudo-tetragonal reciprocal-lattice units, equivalent to the observed in-plane stripe wave vector under the choice of orthorhombic domain~\cite{Zhao2025SciBull,Chen2024NatCommun,Gupta2025NatCommun}.  The correlated calculation thus reproduces the observed commensurate modulation.  By comparison, the selected bare-band random-phase approximation (RPA) reference peaks near $(0,0.70)\pi$ [Fig.~\ref{fig:susceptibility}(a)].  Including correlations in the propagator and particle--hole response recovers the experimentally selected wave vector missed by this bare-band reference.

To resolve the bilayer structure, let $\mathcal L$ exchange the two NiO$_2$ layers without changing the in-plane sublattice or orbital.  We use $(I-\mathcal L)/2$ to select the interlayer-AFM spin-density combination, in which the two layers fluctuate out of phase, and $(I+\mathcal L)/2$ to select the interlayer-FM combination, in which they fluctuate in phase.  These two interlayer-alignment sectors are exact in the tetragonal HP model, whereas orthorhombicity weakly mixes them in LP; the LP labels therefore denote their dominant projected character.

\begin{figure*}[t]
 \includegraphics[width=\textwidth]{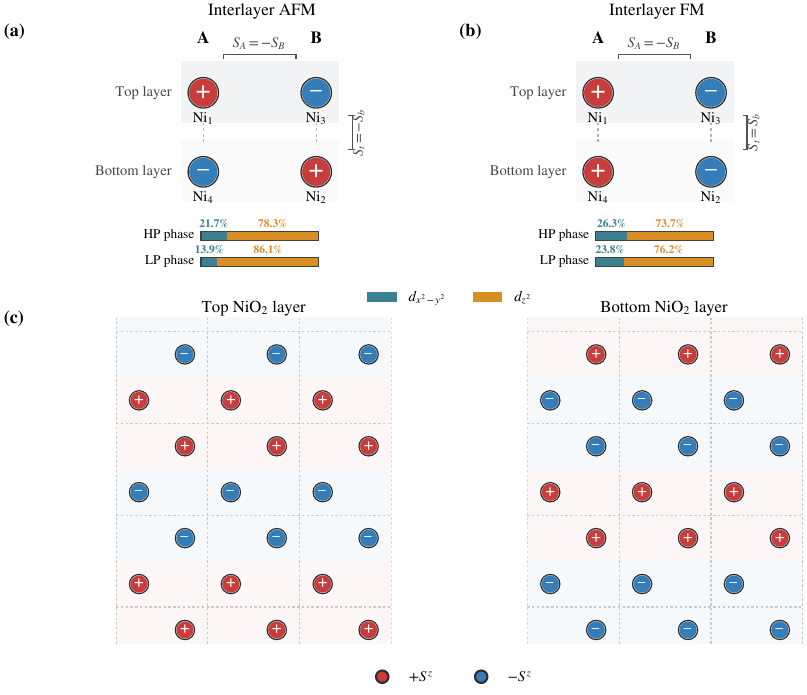}
 \caption{Interlayer magnetic channels and the LP double-stripe SDW pattern.  (a,b) Representative A/B-antiphase local spin-density modes with interlayer-AFM and interlayer-FM alignment.  Stacked bars show the orbital fractions of the local spin-density component; LP representatives are evaluated at $(0,1)\pi$ and HP representatives at their respective branch peaks.  (c) Real-space reconstruction of the LP leading response eigenvector at $\QQ_{\mathrm{LP}}/\pi=(0,1)$, separately in the two layers.  Red and blue indicate opposite signs of the local spin modulation.  Parameters are those of Table~\ref{tab:mode_eigenvalues}.}
 \label{fig:bilayer_modes}
\end{figure*}

We compare the peak susceptibilities of the interlayer AFM and FM channels.  The two peaks need not occur at the same wave vector.  Both channels consist almost entirely of orbital-diagonal local spin-density fluctuations, mainly of $d_{z^2}$ character.  Representative A/B-antiphase patterns are shown in Fig.~\ref{fig:bilayer_modes}(a,b).  As shown in Table~\ref{tab:mode_eigenvalues}, even the strongest remaining mode is much weaker than either channel.  In LP the AFM peak exceeds the FM peak by more than an order of magnitude, identifying the dominant fluctuation associated with the observed SDW.  We retain the weaker FM sector for the later pairing analysis, where the sign as well as the magnitude of each channel's contribution matters.

\begin{table}[b]
 \caption{Brillouin-zone maxima of the leading interlayer-AFM and interlayer-FM projected branches, in eV$^{-1}$.  The last column gives the largest eigenvalue among the remaining spin-fluctuation modes.  Both LP and HP use $\beta=50$~eV$^{-1}$, $U=5$~eV, and $J=0.6$~eV.}
 \label{tab:mode_eigenvalues}
 \centering
 \begin{ruledtabular}
  \begin{tabular}{lccc}
   Phase & $\lambda^{\mathrm{AFM}}$ & $\lambda^{\mathrm{FM}}$ & $\lambda_{\max}^{\mathrm{other}}$ \\
   \hline
   LP & 43.64 & 4.05 & 1.01 \\
   HP & 28.73 & 4.41 & 1.31 \\
  \end{tabular}
 \end{ruledtabular}
\end{table}

The momentum fixes the intercell modulation, while the eigenvector fixes the relative orbital and layer amplitudes.  Combining them with the intracell coordinates and Fourier phases produces Fig.~\ref{fig:bilayer_modes}(c): pairs of parallel spin rows alternate in sign and the two layers are antiphase.  Two features of the calculated fluctuation pattern have direct neutron counterparts.  First, the excitations measured by Chen \textit{et al.}~\cite{Chen2026NatMater} are centered at $(0,1/2,5/2)$ in orthorhombic reciprocal-lattice units: their in-plane component coincides with the $(0,\pi)$ maximum in Fig.~\ref{fig:susceptibility}(c).  Second, the measured intensity modulation along the out-of-plane direction indicates antiferromagnetic interlayer coupling, consistent with the opposite signs on vertically aligned Ni sites in Fig.~\ref{fig:bilayer_modes}(c).  Thus the static response captures both the observed in-plane periodicity and the relative alignment within a bilayer.
At ambient pressure, Luo \textit{et al.}~\cite{Luo2026SpinWave} find the same in-plane stripe period and predominantly antiferromagnetic correlations between the layers.

\subsection{\texorpdfstring{Competition between symmetry-related ordering vectors and suppression of SDW order}{Competition between symmetry-related ordering vectors and suppression of SDW order}}
\label{subsec:multiq_result}

The HP susceptibility in Fig.~\ref{fig:susceptibility}(d) has maxima at $\pm\QQ_x$ and $\pm\QQ_y$, with $\QQ_x/\pi=(2/3,0)_{\mathrm A}$ and $\QQ_y/\pi=(0,2/3)_{\mathrm A}$.  A $90^\circ$ rotation within the NiO$_2$ plane maps the pair of peaks on the $q_1$ axis onto the pair on the $q_2$ axis.  The two orientations have the same peak strength, shape, and symmetry-transformed eigenvector.  They are two orientations of the same predominantly $d_{z^2}$, interlayer-AFM internal channel.  Figures~\ref{fig:susceptibility} and~\ref{fig:bilayer_modes} therefore distinguish two changes from LP to HP: the preferred wave vector changes, and tetragonal symmetry makes two orientations equally susceptible.  The internal layer and orbital character remains similar to that associated with the LP double stripe, while the FM response stays much weaker in both phases.

Despite the strong interlayer-AFM fluctuations in HP, competition between the symmetry-related wave vectors $\QQ_x$ and $\QQ_y$ may suppress static single-$Q$ SDW order.  To investigate this possibility, we evaluate the quartic interaction between the two magnetic modes using the leading DBSE eigenvector at each peak and the DMFT Green function from the same HP reference calculation.

Let $\bm M_x$ and $\bm M_y$ describe the three-component SDW amplitudes at $\QQ_x$ and $\QQ_y$.  They are complex, with negative-$\QQ_\alpha$ amplitudes fixed by conjugation.  Spin-rotation and translation symmetry permit quartic invariants built from their intensities $\rho_\alpha=|\bm M_\alpha|^2$ and scalar products; tetragonal rotations and mirrors relate the two orientations~\cite{Christensen2018PRX}.  In the $u,g,w$ notation~\cite{Brydon2011PRB,Fernandes2012PRB}, retaining the additional complex-field invariant gives
\begin{equation}
 \begin{aligned}
 F={}&r_0(\rho_x+\rho_y)
 +\frac{u}{4}(\rho_x+\rho_y)^2
 -\frac{g}{4}(\rho_x-\rho_y)^2\\
 &+\frac{w}{2}\left(
 |\bm M_x\!\cdot\!\bm M_y|^2
 +|\bm M_x\!\cdot\!\bm M_y^*|^2\right)\\
 &+v\sum_{\alpha=x,y}
 \left(|\bm M_\alpha\!\cdot\!\bm M_\alpha|^2-\rho_\alpha^2\right).
 \end{aligned}
 \label{eq:landau_multiq}
\end{equation}
The coefficients $u,g$ couple the intensities, and $w$ couples spin orientations.  The term proportional to $v$ distinguishes complex-vector configurations and vanishes for real amplitudes.  The magnetic mass $r_0$ is the quadratic curvature of $F$, and hence the inverse collective susceptibility at a peak~\cite{Fernandes2012PRB}.  Away from it, $\chi_\alpha^{(0)}(\qq)=1/[r_0+\epsilon_\alpha(\qq)]$, with $\epsilon_\alpha\geq0$ vanishing at $\QQ_\alpha$.  As $r_0$ approaches zero from above, the static susceptibility at the peak grows, signaling the approach to a continuous SDW instability.

At each peak $\QQ_\alpha$ ($\alpha=x,y$), we use the leading eigenvector $v_1(\QQ_\alpha)$ of Eq.~(\ref{eq:susceptibility_eigenproblem}).  Its component $[v_1(\QQ_\alpha)]_{(a,b)}$ gives the amplitude of the spin bilinear $O^z_{ab}$ in that mode and sets the coupling for orbital pair $(a,b)$.  We expand the electronic free energy $-T\Tr\ln(1-GV)$ in the magnetic fields and use the DMFT Green function to evaluate its quartic term $F_4$~\cite{Hertz1976PRB,Millis1993PRB,Brydon2011PRB}:
\begin{equation}
 \begin{aligned}
 \bigl[V_{\kk+\QQ_\alpha,\kk}[\bm M]\bigr]_{ab}
 &=-[v_1(\QQ_\alpha)]_{(a,b)}
      \frac{\bm M_\alpha\cdot\bm\sigma}{\sqrt{2}},\\
 F_4[\bm M]&=\frac{T}{4N_k^{\mathrm{tot}}}\Tr(GV)^4 .
 \end{aligned}
 \label{eq:magnetic_source}
\end{equation}
Here $G$ is the converged paramagnetic DMFT Green function, $\bm\sigma$ denotes the Pauli matrices, and the reverse transfer is the Hermitian conjugate.  The trace sums closed sequences of four transfers from $\pm\QQ_x,\pm\QQ_y$ over momentum, Matsubara frequency, orbital, and spin, retaining the Bloch phases across reciprocal-cell boundaries; $N_k^{\mathrm{tot}}$ counts electronic momenta.

To determine the four couplings, we evaluate $F_4$ for four field configurations at the same total intensity $M^2=\rho_x+\rho_y$.  In units of $M$, the field pairs $(\bm M_x,\bm M_y)$ are $(\hat{\bm e}_z,0)$ for a single-$Q$ stripe, $(\hat{\bm e}_z,\hat{\bm e}_x)/\sqrt{2}$ and $(\hat{\bm e}_z,\hat{\bm e}_z)/\sqrt{2}$ for equal-amplitude double-$Q$ fields with perpendicular and parallel spin polarizations, respectively, and $((\hat{\bm e}_x+i\hat{\bm e}_y)/\sqrt{2},0)$ for a circular single-$Q$ helix.  Here $\hat{\bm e}_i$ are unit vectors in spin space.  Denote the four values of $F_4/M^4$ by $B_{\rm s},B_\perp,B_\parallel,B_{\rm h}$, respectively.  Substituting the same fields into Eq.~(\ref{eq:landau_multiq}) and equating coefficients gives $u=4B_\perp$, $g=4(B_\perp-B_{\rm s})$, $w=4(B_\parallel-B_\perp)$, and $v=B_{\rm s}-B_{\rm h}$.  For HP at $\beta=50$, we obtain $u\simeq9.74\times10^{-2}$, $g\simeq-3.49\times10^{-3}$, $w\simeq5.48\times10^{-2}$, and $v\simeq-1.73\times10^{-4}$, all in eV$^{-3}$.

To obtain the mass feedback, we average one pair of fields in each quartic term, leaving a quadratic term for the remaining pair.  This Hartree, or fluctuation mean-field, contraction uses the paramagnetic averages $\langle\bm M_\alpha\rangle_0=0$ and $\langle M_{\alpha i}M_{\gamma j}^*\rangle_0=\delta_{\alpha\gamma}\delta_{ij}I_\alpha$, with vanishing anomalous averages~\cite{Fernandes2012PRB,Christensen2016PRB}.  Here $I_\alpha$ is the variance per complex spin component; each conjugate peak pair is counted once.  The coefficients $A_s$ and $A_c$ multiply fluctuations of the same orientation and its partner, respectively.  Averaging the quartic curvature for $N_s=3$ spin components gives
\begin{equation}
 \begin{aligned}
 \delta r_\alpha\delta_{ij}
 &=\left\langle\frac{\partial^2 F_4}
 {\partial M_{\alpha i}^*\partial M_{\alpha j}}\right\rangle_0,\\
 A_s
 &=\frac{N_s+1}{2}(u-g)-2(N_s-1)v,\\
 A_c
 &=\frac{N_s}{2}(u+g)+w,\qquad N_s=3.
 \end{aligned}
 \label{eq:hartree_coefficients}
\end{equation}
Terms involving only one orientation give $A_s$; the mixed-intensity and scalar-product terms give $A_c$.  The resulting masses separate these two contributions explicitly:
\begin{equation}
 \begin{aligned}
 r_x^{\mathrm{eff}}&=r_0+A_s I_x+A_c I_y,\\
 r_y^{\mathrm{eff}}&=r_0+A_s I_y+A_c I_x.
 \end{aligned}
 \label{eq:hartree_mass}
\end{equation}

Since susceptibility is the inverse quadratic curvature, replacing $r_0$ by $r_\alpha^{\mathrm{eff}}$ gives
\begin{equation}
 \chi_\alpha^{\mathrm H}(\qq)=
 \frac{\chi_\alpha^{(0)}(\qq)}
 {1+\delta r_\alpha\chi_\alpha^{(0)}(\qq)},
 \qquad \delta r_\alpha=r_\alpha^{\mathrm{eff}}-r_0.
 \label{eq:response_hartree}
\end{equation}
For HP $\LNO$, the calculated quartic coefficients satisfy $u+g>0$ and $w>0$, so Eq.~(\ref{eq:hartree_coefficients}) gives $A_c>0$.  We obtain $A_s\simeq0.203$ and $A_c\simeq0.196$~eV$^{-3}$.  It follows from Eq.~(\ref{eq:hartree_mass}) that fluctuations near $\QQ_y$ raise the effective magnetic mass at $\QQ_x$ by $A_c I_y$, and conversely.  The positive cross term increases the denominator in Eq.~(\ref{eq:response_hartree}), opposing the divergence of the susceptibility that signals the onset of single-$Q$ SDW order.  Near a magnetic instability, where the inverse susceptibility is small, this mass correction from the quartic terms may be particularly important.

An instructive parallel is ambient-pressure FeSe: neutron scattering detects both stripe and N\'eel spin fluctuations in the absence of long-range magnetic order~\cite{Wang2016FeSe}, and calculations attribute the suppression of order to competition among magnetic states~\cite{Glasbrenner2015FeSe}.  We propose a related mechanism in HP $\LNO$, with a different pair of competitors: $\QQ_x$ and $\QQ_y$ are symmetry-related orientations of the same interlayer-AFM mode.  This competition provides a microscopic mechanism for suppressing single-$Q$ SDW condensation without requiring the underlying interlayer-AFM fluctuations to weaken.  Whether the surviving fluctuations favor superconductivity depends on how they scatter Cooper pairs.

\subsection{\texorpdfstring{Pairing by interlayer spin fluctuations and its control at fixed $C_4$ symmetry}{Pairing by interlayer spin fluctuations and its control at fixed C4 symmetry}}
\label{subsec:tperp_result}

\begin{figure*}[t]
 \includegraphics[width=\textwidth]{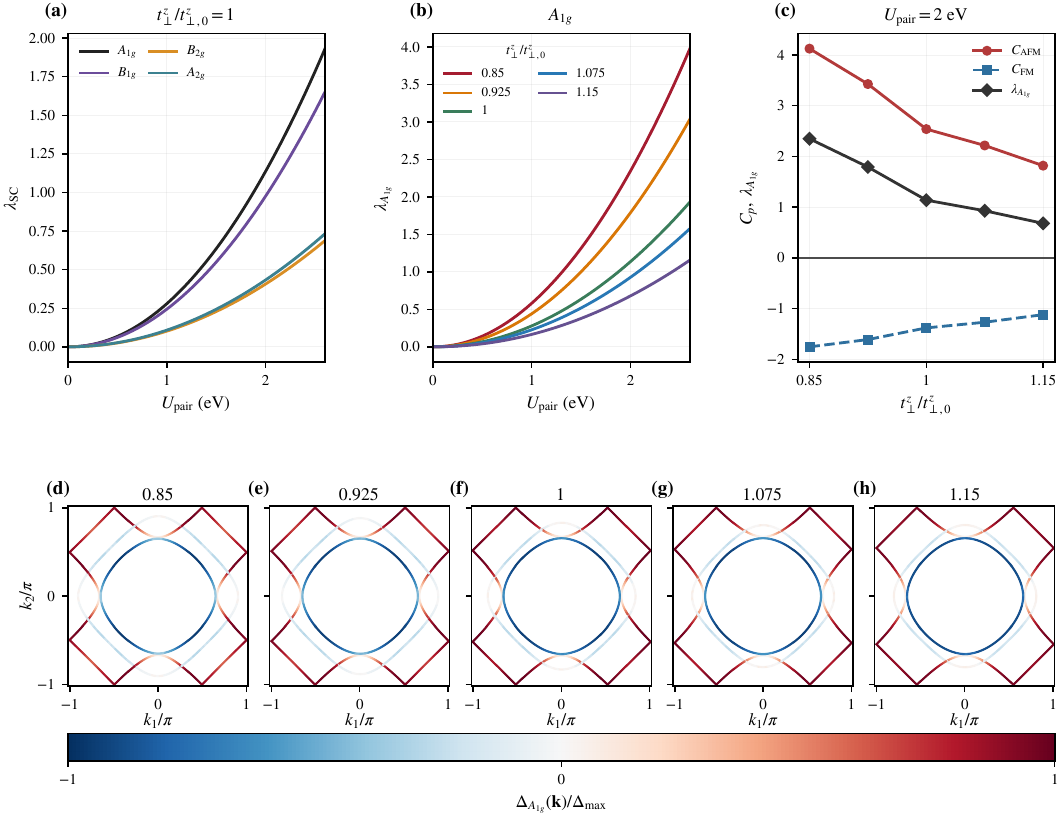}
 \caption{Pairing contributions of the interlayer magnetic sectors.  (a) Leading eigenvalues in the four even-parity $D_{4h}$ representations at $t_\perp^z/t_{\perp,0}^z=1$.  (b) $A_{1g}$ eigenvalue for the five hopping ratios.  (c) Signed fixed-state contributions $C_p$ at $U_{\mathrm{pair}}=2$~eV, evaluated using each ratio's weighted eigenvector $\phi_{A_{1g}}$.  (d--h) Relative gap amplitudes on the static DMFT Fermi surface at each hopping ratio; opposite signs are shown in different colors.  Theoretical parameters are $\beta=50$~eV$^{-1}$, $U=5$~eV, $J=0.6$~eV.}
 \label{fig:pairing}
\end{figure*}

We next examine how interlayer-AFM and interlayer-FM fluctuations contribute to superconducting pairing.  We construct the pairing kernel from the original DBSE susceptibility, not the Hartree-corrected response.

We first establish the unmodified HP pairing baseline at $t_\perp^z/t_{\perp,0}^z=1$.  Figure~\ref{fig:pairing}(a) compares the even-parity representations as $U_{\mathrm{pair}}$ varies.  The leading solution is $A_{1g}$, with $B_{1g}$ as its closest competitor, consistent with several bilayer nickelate studies~\cite{Liu2023Pairing,Yang2023Pairing,Gu2025PRB,Qu2024PRL,Sakakibara2024PRL,Luo2024NPJ,Zhang2024NatCommunTheory}.  The $A_{1g}$ gap changes sign between the central and outer Fermi-surface sheets [Fig.~\ref{fig:pairing}(f)].
We decompose the spin-fluctuation-mediated kernel into its interlayer-AFM and interlayer-FM sectors.  For the contribution $K_p$ generated by sector $p$, the signed projection onto the normalized full $A_{1g}$ solution is $C_p=\langle\phi_{A_{1g}}|K_p|\phi_{A_{1g}}\rangle$.  Positive and negative $C_p$ respectively enhance and reduce the eigenvalue of this same gap.  Together with the separately retained instantaneous term and small intersector numerical remainder, these fixed-state contributions reconstruct the full eigenvalue; they are not solutions reoptimized after deleting a sector.

At the reference hopping [Fig.~\ref{fig:pairing}(c)], the interlayer-AFM sector makes the largest positive contribution to the $A_{1g}$ solution; the FM sector partly cancels it.  The fluctuations most favorable to pairing in HP thus have the $d_{z^2}$-rich layer character associated with the LP double stripe, even though their peak wave vector has changed.  Taken together, the two calculations suggest why strong pairing need not be preempted by static SDW order: competition between peak orientations can hinder magnetic condensation, while the underlying AFM channel still mediates pairing.  This may be one reason for the high superconducting transition temperature under pressure.

These results suggest two criteria for tuning pairing: preserve the equivalence of the two in-plane ordering directions, and strengthen the AFM contribution relative to the opposing FM contribution.  The vertical $d_{z^2}$--$d_{z^2}$ hopping $t_\perp^z$ is a natural choice: it changes the bonding--antibonding splitting of the orbital most prominent in the AFM mode without distinguishing the two in-plane axes~\cite{Luo2023PRL,Christiansson2023PRL,Lechermann2023PRB,Qu2024PRL,Sakakibara2024PRL}.  We therefore vary $t_\perp^z$ and track both the peak degeneracy and the net pairing eigenvalue.
The ratio to the unmodified HP value $t_{\perp,0}^z\simeq-0.6024$~eV is scanned over $0.85$, $0.925$, $1$, $1.075$, and $1.15$, leaving other TB parameters unchanged.  Each point has its own HP DMFT+DBSE solution at $\beta=50$~eV$^{-1}$, $U=5$~eV, $J=0.6$~eV, and $N=6$.

\begin{figure*}[t]
 \includegraphics[width=\textwidth]{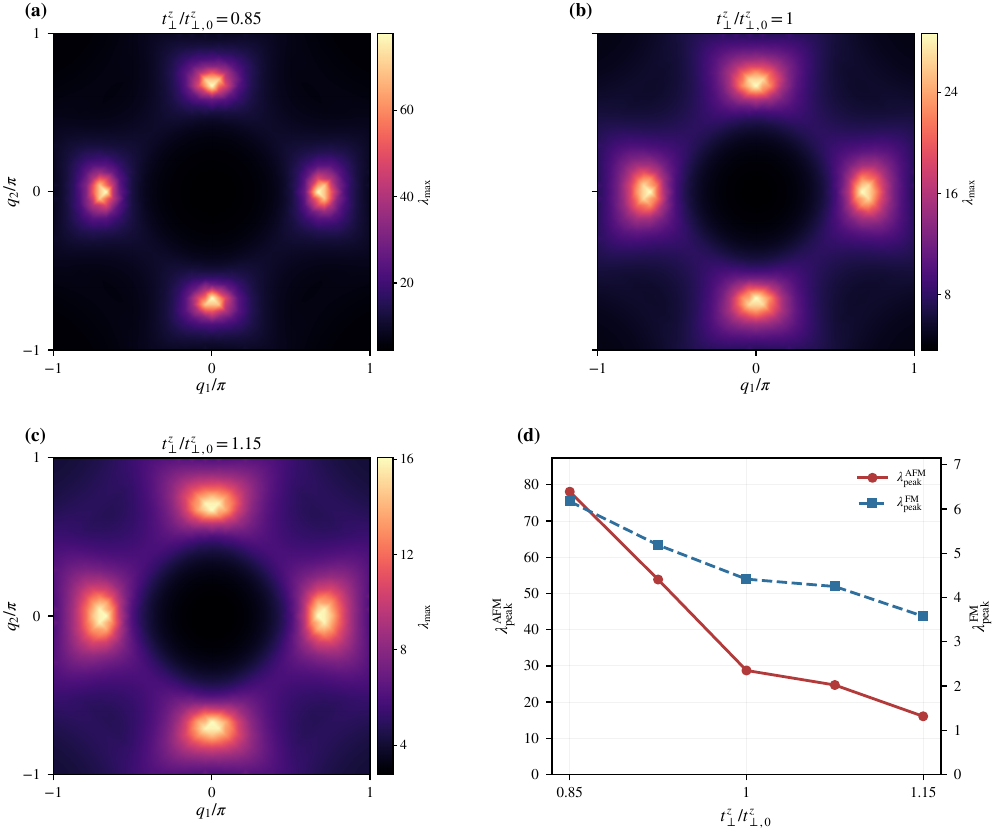}
 \caption{$C_4$-preserving control of magnetic fluctuations by interlayer hopping.  (a--c) Largest eigenvalues of the complete HP DBSE magnetic response for $t_\perp^z/t_{\perp,0}^z=0.85$, 1, and 1.15, respectively.  (d) Brillouin-zone peak eigenvalues in the interlayer-AFM and interlayer-FM sectors for all five ratios.  Separate linear left and right axes expose both scales.  Reducing $|t_\perp^z|$ enhances the AFM peak much more strongly than the FM peak while the physical $C_4$ star remains degenerate.  Each map has an independent color scale.}
 \label{fig:tperp_scan}
\end{figure*}

Figures~\ref{fig:tperp_scan}(a--c) show representative susceptibility maps, while panel (d) resolves their peak strengths by interlayer alignment.  All five calculated maps retain the $C_4$-related peak degeneracy.  Across the sampled interval, reducing $|t_\perp^z|$ enhances the interlayer-AFM peak by nearly a factor of five, whereas the FM peak changes by less than a factor of two.  The response is therefore enhanced selectively rather than uniformly.  A reduced $d_{z^2}$ bonding--antibonding splitting changes the electronic transitions available to interlayer-AFM fluctuations; the self-consistent propagator and local vertex also respond to that change.  The observed trend concerns this combined correlated response, not the geometry of a single Fermi-surface sheet alone.

We next examine whether this selective magnetic enhancement produces a net pairing benefit, using each ratio's response, static DMFT Fermi surface, velocities, and orbital matrix elements.  The scan results in Fig.~\ref{fig:pairing}(b,c) show that reducing $|t_\perp^z|$ increases the positive AFM contribution and the full $A_{1g}$ eigenvalue.  Between the endpoints, the AFM gain is about 3.6 times the additional FM penalty.  The gap retains opposite signs on central and outer sheets [Fig.~\ref{fig:pairing}(d--h)].  Thus, $A_{1g}$ pairing strengthens while the $C_4$-related peaks remain degenerate.  We evaluate the quartic feedback only at the reference hopping.

Experimentally, the target is the inner-apical Ni--O--Ni path while preserving equivalent in-plane axes.  Films on square-lattice SrLaAlO$_4$ or LaAlO$_3$ substrates offer substrate-mismatch and thickness controls of biaxial strain, which already tunes superconducting properties~\cite{Ko2025NatureFilm,Osada2025CommunPhys}.  Superconducting films can have an expanded $c$ axis and elongated out-of-plane Ni--O bonds, and measured-structure calculations find that compressive epitaxy reduces the ratio of interlayer $d_{z^2}$ to in-plane $d_{x^2-y^2}$ hopping~\cite{Bhatt2026NatureStrain}.  In-plane structural control, rather than $c$-axis compression alone, can therefore be important.  A nearly square biaxial constraint could retain comparable fluctuations at both orientations while modifying the bilayer hopping balance.  Diffraction and atomic-resolution microscopy can calibrate the inner-apical bond response; tracking both diffuse magnetic peak intensities and the static SDW onset under strain would probe the proposed link between symmetry, magnetic competition, and pairing.

For bulk crystals, a possible route is to combine pressure stabilizing the HP structure with an independently controlled $c$-axis strain component.  A tensile $c$-axis component, or reduced compression along $c$ relative to the plane, could lengthen the inner-apical path while preserving equivalent in-plane axes.  Multiaxial stress on oriented microcrystals is a prospective implementation.  In either films or bulk samples, measured structures should be mapped back to Wannier parameters, because strain also changes in-plane hoppings, bond angles, and crystal fields.  The proposed signature is enhancement of both symmetry-related magnetic peaks together with a larger pairing scale in the same gap channel.

\section{Remarks and Summary}
\label{sec:conclusion}

The LP double-stripe response and the leading HP pairing interaction share a similar $d_{z^2}$-rich interlayer-AFM internal channel, but differ in their momentum selection.  In LP situation, the in-plane periodicity and AFM layer alignment of the calculated fluctuation pattern agree with single-crystal neutron scattering data.  In HP situation, the spin fluctuations at either of the two $C_4$-related peaks raise the inverse collective susceptibility at the other.  Competing ordering directions can thus suppress long-range single-$Q$ order without requiring the underlying interlayer-AFM fluctuations to weaken.  In the pairing kernel, it is precisely this AFM channel that makes the largest positive contribution to the sign-changing $A_{1g}$ gap; the interlayer-FM channel only partly offsets it.  This distinction between losing static magnetic order and losing the spin fluctuations that mediate pairing suggests one reason why $\LNO$ can sustain a high superconducting transition temperature under pressure.

In summary, our present investigation reveals the evolution from the low-pressure spin-density wave phase to high-pressure  superconducting phase of bilayer $\LNO$, as well as how crystal symmetry reorganizes correlated spin fluctuations.  We show that the low pressure response selects $\QQ_{\mathrm{LP}}/\pi=(0,1)$ in the Amam structure, consistent with the measured stripe periodicity.  Its leading eigenmode is a predominantly $d_{z^{2}}$ local spin-density fluctuation with interlayer antiferromagnetic alignment.  In high pressure, this channel remains strong but peaks at two $C_4$-related wave vectors.  Spin fluctuations near one wave vector increase the inverse collective susceptibility at the other.  This competition can suppress static single-$Q$ order without quenching the interlayer antiferromagnetic fluctuations, which provide the dominant positive contribution to sign-changing $A_{1g}$ pairing. Reducing the magnitude of the vertical $d_{z^2}$ hopping while preserving $C_4$ symmetry further strengthens pairing: the antiferromagnetic contribution grows more than the opposing interlayer ferromagnetic contribution.  Calibrated epitaxial strain or anisotropic stress offers a prospective way to implement this control.

\begin{acknowledgments}

This work is supported by the National Natural Science Foundation of China (NSFC) under Grant Nos. 11974354, 12504013, and the CASHIPS Director Fund under Grant No. YZJJ202207-CX. Numerical  calculations were partly performed in the Center for Computational Science of CASHIPS, the ScGrid of Supercomputing Center, Computer Network Information Center of Chinese Academy of Sciences, and the Hefei Advanced Computing Center.

\end{acknowledgments}

\end{document}